\documentclass[aps,prl,reprint,longbibliography,amsmath,amssymb,superscriptaddress]{revtex4-2}
\usepackage{graphicx}
\usepackage[hidelinks]{hyperref}
\newcommand{\KL}{D_{\rm KL}}
\newcommand{\err}{P_{\rm err}}
\begin{document}
\title{Two Bits of Irreversibility}
\author{Surachate Limkumnerd}
\email{surachate.l@chula.ac.th}
\affiliation{Department of Physics, Faculty of Science, Chulalongkorn University, Bangkok 10330, Thailand}
\date{\today}
\begin{abstract}
In a finite driven Markov jump network at stationarity, four
readings can preserve the optimal equal-prior verdict on time's
arrow and both mean log odds rates. Three cannot. Applied to each
of two independent movies, such a rule halves the error exponent
for finding the reversed one. On a ring with one slow link, we
optimize $M$ readings for weighted overlap alone. In the
large-ring limit the rate loss falls as $M^{-2}$ for circulation,
as $M^{-1}$ at coexistence and exponentially for localization. A
fixed recorder with finite irreducible joint Markov dynamics
retains neither mean rate.
\end{abstract}
\maketitle

One bit records which way a movie most likely ran. In a driven
steady state the mean log odds and the mean entropy produced grow
linearly with time~\cite{Seifert2012,Parrondo2009,Roldan2015}. Must
the final record grow too? Even two bits can take many states to write.

A particle hops between equivalent sites on a ring, four times as
often clockwise as counterclockwise. It takes one net clockwise
step in one movie and ten in another of the same duration. With
equal priors the odds for forward playback are four to one in the
first movie and over a million to one in the second. Keeping the
sign alone gives both movies the same odds. We must now compare
the probabilities of \emph{all} positive counts under the two
directions of playback.

We average the log odds in favor of the true direction separately
over forward and reversed movies. These means agree for complete
movies but can differ after compression. A second bit for strong
or weak evidence, judged against the typical count for that
duration, recovers the full growth rate of each mean and
keeps the optimal decision. Three readings cannot do both. A
single weak reading would merge opposite verdicts.

Now put two independent particles on identical rings with opposite
drives, assigned by a fair coin. Given the same counts of one and
ten, which particle is driven clockwise? Reversing the drive swaps
the jump rates, so the odds favor the second by $4^{10}/4=262\,144$
to one. The cameras could compare counts and save the answer
in one bit. Suppose each must first save its own two bits.
For long enough movies both report weak forward. The odds are
now even. How much longer must we watch to identify the
clockwise drive? As the target error tends to zero, twice as long.

How much can an extra bit tell us about rare currents? One slow
link on a large ring scarcely affects the mean entropy production
rate, yet the particle can linger there for most of a
movie~\cite{VGG2014,GVG2014}. Which currents must we distinguish?
The answer depends on whether the particle circles, lingers or
divides its time between the two motions. At coexistence a whole
interval of currents needs fine resolution.

\textit{What should count as strong evidence?}---Let $P$ describe
stationary histories of a finite irreducible Markov jump process with
bidirectional transitions and $Q$ their time reversals. We resolve
each jump and take the states to be unchanged by time reversal.
The entropy produced in time $T$, in units of the Boltzmann
constant $k_{\rm B}$, is the log likelihood ratio
$\Sigma_T=\ln(dP/dQ)$, including the change in system entropy.
On the original ring clockwise steps add $\ln4$ and counterclockwise
steps subtract as much, whichever way the movie runs. In units
where the counterclockwise rate is unity, the mean entropy production
rate is $\sigma=3\ln4$. In general we take $\sigma>0$, with
$\langle\Sigma_T\rangle_P=-\langle\Sigma_T\rangle_Q=\sigma T$.

Let $p_i$ and $q_i$ be the probabilities of reading $i$ under $P$
and $Q$. With equal priors the reading gives log odds $\ln(p_i/q_i)$
for forward playback. The forward mean and the minimum probability
of a wrong decision are
\begin{equation}
 \KL(p\Vert q)=\sum_i p_i\ln\frac{p_i}{q_i},\quad
 2\err=\sum_i\min(p_i,q_i).
 \label{eq:means}
\end{equation}
The first quantity is the Kullback--Leibler divergence. The reverse
mean is $\KL(q\Vert p)$. A bit can give odds of a million
to one although its Shannon entropy never exceeds $\ln2$.
A display for $M$ readings needs $\lceil\log_2 M\rceil$ bits.
We allow unlimited working memory.

\begin{figure}[t]
\includegraphics[width=\columnwidth]{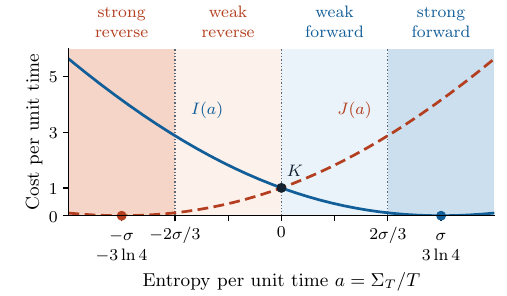}
\caption{\label{fig:record}Four readings on the ring with rates 4 and 1.
Forward (solid) and reverse (dashed) costs vanish at opposite means
and cross at the error exponent $K=1$. The outer cuts $\pm b_T/T$,
shown at $\pm2\sigma/3$ with $\sigma=3\ln4$, approach $\pm\sigma$
from inside as $T$ grows.}
\end{figure}

Write $a=\Sigma_T/T$. A forward fluctuation near $a$ costs $I(a)$
per unit time, with probability $e^{-TI(a)}$ on the exponential
scale. The interval about $a$ shrinks after the long-time limit.
Since $dQ=e^{-\Sigma_T}dP$, the reverse probability on this scale
is $e^{-Ta}e^{-TI(a)}$, giving the cost $J(a)=I(a)+a$.
Playing the movie backward changes $a$ to $-a$,
so $J(a)$ is also $I(-a)$~\cite{LebowitzSpohn1999}.
Between $-\sigma$ and $\sigma$, $I$ decreases and $J$ increases
(Fig.~\ref{fig:record}). The least costly way to get the sign wrong
is to end near zero. The full movie therefore gives
\begin{equation}
 \err^{\rm path}=\exp[-TK+o(T)],\qquad K=I(0).
 \label{eq:error}
\end{equation}
Here $o(T)$ grows more slowly than $T$. On the uniform ring the
independent Poisson counts have means $4T$ and $T$. A tie is
most likely near $2T$ each, giving $K=(\sqrt4-\sqrt1)^2=1$
by Stirling's formula. The odds for a positive sign grow as
$e^{T+o(T)}$, those for a typical positive count as
$e^{(3\ln4)T+o(T)}$.

Call positive evidence strong when $\Sigma_T\ge b_T$. Let $b_T/T$
approach $\sigma$ from below while the gap $\sigma T-b_T$ grows in
units of the standard deviation of $\Sigma_T$. Almost every forward
movie then gives this reading. Under reversal it costs
$J(\sigma)=\sigma$ in the limit, giving log odds $\sigma T+o(T)$.
Make the opposite cut at $-b_T$ and keep the sign for the remaining
movies. The sign retains the optimal decision at any $T$, with
either choice at zero. Both mean log odds grow as $\sigma T+o(T)$.
Why keep the sign even for weak evidence? A single weak reading
would include counts just short of either threshold. As the cuts
approach their respective means, both costs vanish and the error
has zero exponential rate.

Could enormous odds on rare occasions make three readings suffice?
Conditional on $i$ under $P$, the mean of $e^{-\Sigma_T}$ is
$q_i/p_i$. Hence $\ln(p_i/q_i)$ cannot exceed the conditional
mean of $\Sigma_T$. Each jump adds bounded entropy. A Poisson
clock at the largest escape rate bounds the jump count, keeping
$\langle a^2\rangle_P$ bounded at large $T$.
By Cauchy--Schwarz a reading contributes at most
$\sqrt{p_i\langle a^2\rangle_P}$ to the mean rate, vanishing with
$p_i$~\cite[Sec.~S1.C]{SM}.

A reading of nonvanishing forward probability includes typical
movies. Reversal suppresses them by $e^{-\sigma T+o(T)}$, so its
reverse cost cannot exceed $\sigma$. Keeping the mean rate requires
equality for every such reading. The reverse mean needs a separate
reading. Between the means both costs lie below $\sigma$. Neither
strong reading can accept an appreciable fraction of movies near
any such $a$ without lowering its opposite cost. The third must
cover fluctuations arbitrarily close to both means. Both its costs
vanish, as does the error exponent, even for randomized rules
varying with duration.

\textit{What becomes of one step?}---The odds for one net clockwise
step remain four to one however long we watch. Yet the odds for
the weak forward reading grow as $e^{TK+o(T)}$. Under $P$ counts
just below the strong threshold dominate, at vanishing cost.
Under $Q$ counts just above zero dominate, at cost $K$.
The smaller probability costs $K$, the geometric mean $K/2$.
For a complete movie both directions must supply the same history.
By symmetry and convexity $[I(a)+J(a)]/2$ is least at zero,
where it equals $K$.

Giving the forward distribution weight $0<\alpha<1$ defines
the R\'enyi overlap~\cite{VanErven2014}
\begin{equation}
 Z_\alpha=\sum_i p_i^\alpha q_i^{1-\alpha}=\exp[-Th_\alpha+o(T)],
 \label{eq:over}
\end{equation}
where $h_\alpha$, when it exists, measures how fast the histograms
separate. At $\alpha=1/2$ the sum is over geometric means.
Every four-reading record keeping both mean rates and the full
error exponent gives $h_{1/2}=K/2$~\cite{SM}.

\textit{Which drive points clockwise?}---On the uniform ring,
reversing the drive has the same effect as reversing playback.
Shuffle two independent movies of duration $T$, one forward and
one reversed. Apply the same rule independently to each. Which
ran forward? The minimum error satisfies
$2P_{\rm pair}=\sum_{i,j}\min(p_iq_j,q_ip_j)$.
Identical readings force a guess. These terms alone give a lower
bound. Replacing each minimum by the geometric mean gives an
upper bound. With $Z=Z_{1/2}$, Cauchy--Schwarz gives
$Z^2/M\le\sum_i p_iq_i\le 2P_{\rm pair}\le Z^2$.
Thus the error exponent per $T$ is $2h_{1/2}$.

For complete movies the upper bound still holds. Each product
is at least the product of the two single-movie minima, so
$2P_{\rm pair}^{\rm path}\ge(2\err^{\rm path})^2$.
Two complete movies double the exponent from $K$ to $2K$.
Our two bits preserve each separate verdict yet leave the
pair with the exponent $K$ of a single movie.

What do other weights measure? Shuffle $r$ forward and $s$ reversed
movies, all independent. Pick $s$ of them to get at least one
forward movie. Taking the $s$ largest odds minimizes the chance
that all are reversed. The failure exponent per total time
$(r+s)T$ is $h_\alpha$ for $\alpha=r/(r+s)$ (End Matter).

The overlap averages $e^{-(1-\alpha)X}$ over forward movies with
$X=\ln(p_i/q_i)$, or $X=\Sigma_T$ for complete movies. Lowering
$\alpha$ from one toward $1/2$ favors small currents without
changing the drive. Combining the weight with $e^{-TI(a)}$ gives
\begin{equation}
 L_\alpha(a)=I(a)+(1-\alpha)a,\quad
 h_\alpha^{\rm path}=\min_a L_\alpha(a).
 \label{eq:path}
\end{equation}
The excess cost $V_\alpha(a)=L_\alpha(a)-h_\alpha^{\rm path}$
suppresses the contribution near $a$ by $e^{-TV_\alpha(a)}$ on the
exponential scale. When a single rate $a_\alpha$ dominates,
$d h_\alpha^{\rm path}/d\alpha=-a_\alpha$. The slope tells us how
much entropy per unit time these movies produce.

\begin{figure*}[t]
\includegraphics[width=\textwidth]{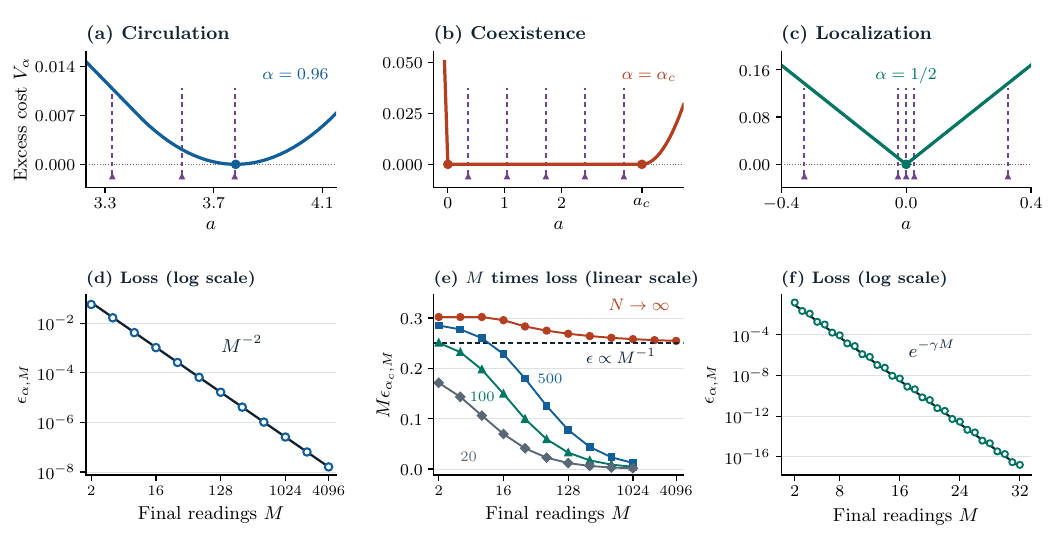}
\caption{\label{fig:phases}Which movies need the finest readings?
The forward probability has weight $\alpha$ in Eq.~(\ref{eq:over}).
Ordinary jump rates stay at 4 and 1, the slow link at $1/2$ either way.
(a)--(c) Excess cost $V_\alpha$ versus entropy per unit time $a$
in the large-ring limit. Vertical dashed lines mark optimal cuts for
six readings. Two fall to the left of (a). At $\alpha_c\simeq0.92021$
all rates from 0 to $a_c\simeq3.416$ minimize the cost.
(d)--(f) Symbols give the least loss $\epsilon_{\alpha,M}$ in overlap
decay rate for $M$ readings with no constraints on the means. In (e)
multiplying the loss by $M$ makes a $1/M$ law horizontal
(dashed limit $0.250822$). Numbers give the ring sizes $N$.
Lines joining symbols guide the eye. Solid reference lines show
(d) $0.270807/M^2$ and (f) the slope of $e^{-1.22260 M}$.}
\end{figure*}

\textit{Which counts can share a reading?}---Group rates in an
interval $[l,r]$ between the two means. The forward probability
comes predominantly from the upper end $r$, the reverse probability
from the lower end $l$. The reading thus contributes to
Eq.~(\ref{eq:over}) with cost
\begin{equation}
 \alpha I(r)+(1-\alpha)J(l).
 \label{eq:cell}
\end{equation}
The least costly reading dominates the sum, so we maximize its cost.
To test a proposed minimum, start at $-\sigma$ and go as far as
Eq.~(\ref{eq:cell}) permits. Repeat to $\sigma$ and extend the outer
intervals beyond the means. Starting farther right can only help
since $J$ increases. This gives the fewest readings needed.

\begin{samepage}
Even a rule using the whole path cannot improve on likelihood
thresholds~\cite{Tsitsiklis1993}. For each $a$, some reading gets
at least $1/M$ of the forward movies near $a$. Their odds scale
as $e^{Ta}$, so the reading costs at most $I(a)$ under $P$ and
$J(a)$ under $Q$.
The rates satisfying both bounds form intervals covering
$[-\sigma,\sigma]$ (End Matter).\par
\end{samepage}

With $M$ readings, let $h_{\alpha,M}^*$ be the best overlap decay
rate. The loss $\epsilon_{\alpha,M}=h_\alpha^{\rm path}-h_{\alpha,M}^*>0$
is also the loss in the optimal selection exponent. For a pair
the minimum error thus increases by a factor
$e^{2T\epsilon_{1/2,M}+o(T)}$.
Keeping both means reserves two readings for strong evidence,
leaving $M-2$ for the overlap. Related tests use
one bit for many independent copies~\cite{MosonyiHiai2022} or a
fixed number of bits for separate blocks~\cite{XuHuang2022}.

\textit{How does the current die away?}---On a ring of
$N$ sites let one link have rate $1/2$ either way~\cite{VGG2014,GVG2014}.
Each net clockwise step adds $\ln4$ on ordinary links and zero on the slow
one. For $\Sigma_T$ we add the log ratio of the initial and final
sites' stationary probabilities.

Take $T\to\infty$ at fixed $N$ and $M$, then $N\to\infty$ before
increasing $M$. The mean rate again approaches $3\ln4$, yet the
cost $K$ of zero current drops from 1 to 0.301898. For $\alpha=0.96$ we
pick one movie from 24 forward and one reversed. The movies
dominating the error show repeated turns, with $a_\alpha\simeq3.78$.
As $\alpha$ falls through $\alpha_c\simeq0.920209$, the selected
entropy rate jumps from $a_c\simeq3.416$ to zero. This is a
dynamical phase transition in the histories dominating the sum.
In a typical unweighted movie the particle keeps circulating.
Reversal gives a second transition at $1-\alpha_c$ (Fig.~\ref{fig:phases}).

\textit{Circulation.}---Above $\alpha_c$ the minimum is smooth, so
$I'(a_\alpha)=-(1-\alpha)$.
Moving either edge of a reading out from $a_\alpha$ by $w$ lowers
the cost in Eq.~(\ref{eq:cell}) by $Aw$ to first order, where
$A=\alpha(1-\alpha)$. A small loss $\epsilon$ thus allows a width
of about $\epsilon/A$ at the minimum and $[\epsilon+V_\alpha(a)]/A$
nearby. Since $V_\alpha$ grows quadratically, only a range of order
$\sqrt{\epsilon}$ needs widths of order $\epsilon$ in our units.
The number of narrow intervals therefore grows as $1/\sqrt{\epsilon}$.
Including the wider intervals gives
\begin{equation}
 \epsilon_{\alpha,M}\simeq
 \frac{2\pi^2 A^2}{I''(a_\alpha)M^2}.
 \label{eq:smooth}
\end{equation}
Reverse circulation below $1-\alpha_c$ gives the same law.

Rounding each observation separately~\cite{PoorThomas1977,BenitzBucklew1989,GuptaHero2003,VillardBianchi2011}
can yield an inverse square from the mean square spread within
an interval~\cite{GuptaHero2003}. Here opposite ends supply the two
probabilities, giving a loss linear in width. The inverse square
comes from the shrinking range of currents needing fine resolution.

\textit{Coexistence.}---At $\alpha_c$ any fraction of the movie can be
spent circling and the rest lingering at the same weighted
cost~\cite{GVG2014}. Thus $V_{\alpha_c}=0$ from zero to $a_c$.
A reading of width $w$ inside loses exactly $Aw$. Narrow readings
must cover this entire interval. Hence
\begin{equation}
 \epsilon_{\alpha_c,M}\simeq A a_c/M.
 \label{eq:coex}
\end{equation}
The reversed movies give the same loss at $1-\alpha_c$.

\textit{Localization.}---For $1-\alpha_c<\alpha<\alpha_c$ the
particle in a dominant movie lingers near the slow link, producing
vanishing entropy per unit time. The minimum at zero has a sharp
corner. The excess cost grows \emph{linearly} with distance from
zero, so each interval can widen in proportion to that distance.
Successive boundaries therefore spread out geometrically. At equal
weight, write $s_c=1-\alpha_c$. For $0\le a\le a_c$ we have
$I(a)=K-s_ca$, so Eq.~(\ref{eq:cell}) permits
\begin{equation}
 r=\frac{1-s_c}{s_c}l+\frac{2\epsilon}{s_c}
 \label{eq:geometric}
\end{equation}
within this range. The multiplying factor is about 11.5. Starting
from zero and using half the readings on either side gives
$\epsilon_{1/2,M}=\exp[-\gamma M+O(1)]$ in our rate units, with
$\gamma=\tfrac12\ln[(1-s_c)/s_c]$.

At equal weight and at coexistence the full overlap decays at
\emph{the same rate} $K$. What does one extra bit buy us?
For a pair, four readings keeping both means and the verdict
lose $K/2\simeq0.151$ in error exponent per total time $2T$.
Devoting all four to identifying the forward movie reduces the
loss to 0.0120. Eight readings cut this loss by a factor of 134
to $8.99\times10^{-5}$. At coexistence the same extra bit halves the
optimized loss, from 0.0755 to 0.0377.

Any finite ring rounds the transition. Enough readings resolve a
smooth minimum and restore Eq.~(\ref{eq:smooth}). With 500 sites,
$M\epsilon_{\alpha_c,M}$ falls from 0.228 at $M=16$ to 0.0121 at
$M=1024$. Its limit is zero at every fixed $N$, but 0.250822
if we take $N\to\infty$ first [Fig.~\ref{fig:phases}(e)].

\begin{figure}[t]
\includegraphics[width=\columnwidth]{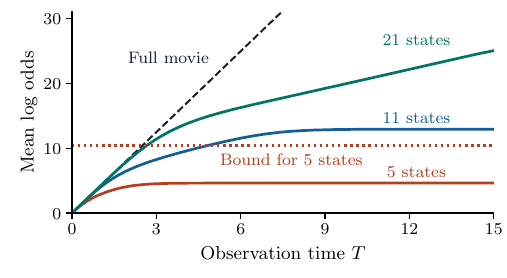}
\caption{\label{fig:recorder}Mean log odds on the homogeneous ring
with rates 4 and 1. The count starts at zero and ignores steps past
either stop. Solid curves use its final distribution from the master
equation. The dashed line gives the full movie, the dotted line the
bound~(\ref{eq:bound}) for five states ($D=4$, $R=5$, $k_{\min}=1$).
The count alone is Markovian since rates are independent of position.}
\end{figure}

\textit{What does it take to write two bits?}---Four dial positions
display the answer. How many do we need while watching? Move the
dial one division with each hop, forward or back. At the upper
stop further clockwise steps leave no trace. A few steps back can
erase the evidence of a long run (Fig.~\ref{fig:recorder}).
Is this failure peculiar to the dial?

Treat the particle and recorder together as a finite autonomous
Markov jump process with at least two states. Both experiments share
the initial distribution, allowed jumps and final readout rule.
Every joint state must be reachable from every other. Rates may
differ between experiments but stay fixed during a run. The
diameter $D$ is the largest number of jumps on a shortest directed
path. Across both experiments let $R$ be the largest escape rate
and $k_{\min}$ the smallest positive jump rate.
At any duration the log odds for each reading satisfy
\begin{equation}
 \left|\ln(p_i/q_i)\right|\le B=D[1+\ln(R/k_{\min})].
 \label{eq:bound}
\end{equation}
Following a shortest route of $d\le D$ jumps with no other jumps
in time $t$ has probability at least $e^{-Rt}(k_{\min}t)^d/d!$
under either law. Waiting supplies the exponential and integrating
over ordered jump times gives $t^d/d!$. For $T\ge D/R$ use the
last $t=D/R$ units of time. From any starting state each final
state then has probability at least $e^{-D}(k_{\min}/R)^D=e^{-B}$,
since $D^d\ge d!$. For shorter runs the probability of at least
$d$ jumps is at most $(RT)^d/d!$, so the powers of $T$ cancel
in the ratio~\cite{SM}. The common readout preserves this bound,
even if we redesign the recorder for each duration so the run
ends before relaxation.

The mean log odds cannot exceed $B$ and the error cannot fall below
$1/(1+e^B)$. A positive mean rate or error exponent requires $B$
to grow at least linearly with $T$. For bounded $R/k_{\min}$ so
must $D$. A shortest path of $D$ jumps visits $D+1$ distinct
states, forcing at least linear growth in recorder states for a
fixed particle system. At fixed joint size $R/k_{\min}$ must grow
at least exponentially. So must the ratio of fastest to slowest
jump rates since the number of exits per state is bounded. For
thermal activation at fixed temperature with bounded ratios of
attempt frequencies, the barrier spread must then grow at least
linearly. This gives no bound on work dissipated.

One net step and ten give the same verdict. Comparing two drives
requires knowing which movie gives stronger evidence. Coexistence
demands the most readings because a whole interval of currents
matters. Four positions display the verdict and its strength.
A dial with fixed stops eventually ceases to improve its odds.

\section*{Data Availability}
The data and code to reproduce the calculations and figures
are available on Zenodo~\cite{LimkumnerdData2026}.

\section*{Conflicts of Interest}
The author declares no conflicts of interest.

\paragraph*{AI Use Disclosure.}
During the preparation of this work, the author used GPT 6.2 Sol under
direct human supervision to assist with exploratory algebraic derivations,
cross-checking asymptotic expansions, prototyping numerical and plotting
scripts, and identifying cross-disciplinary literature. The author
formulated the research questions, physical models, and proof strategies,
directed all AI interactions through targeted technical prompts, and
independently verified every analytical derivation, limit exchange,
numerical output, and cited reference. The author reviewed and refined
all manuscript content and takes full responsibility for the accuracy
and integrity of the published work.

\bibliography{references,supplement-note}
\section*{End Matter}

\textit{A partition for the most accurate record.}---At a fixed number
of readings one may take a subsequence along which every probability
has a limiting exponential cost. Denote the forward and reverse costs
of reading $i$ by $u_i$ and $v_i$. The argument following
Eq.~(\ref{eq:cell}) says that the sets of rates satisfying both
$u_i\le I(a)$ and $v_i\le J(a)$ cover $[-\sigma,\sigma]$. By monotonicity
each nonempty set is an interval. Starting at the left end, take the
interval reaching farthest right, and repeat from there. Each piece
$[l,r]$ so obtained has $I(r)\ge u_i$ and $J(l)\ge v_i$ for the
reading supplying it. The same thresholds thus do at least as well
for every weight $\alpha$. In particular,
\begin{align}
 h_{\alpha,M}^*={}&\max_{\{a_i\}}\min_{1\le i\le M}
 [\alpha I(a_i)+(1-\alpha)J(a_{i-1})],\\
 &-\sigma=a_0\le a_1\le\cdots\le a_M=\sigma .\nonumber
\end{align}
A positive-width piece containing a minimum of $L_\alpha$ lowers
the cost strictly, even at an endpoint. Compactness makes the loss
strict for any fixed $M$. Reserving the two strong readings for the
means leaves exactly the unconstrained optimum for $M-2$ readings.
For $M=4$, retaining both means and the full error exponent fixes
the four cost pairs $(u_i,v_i)$ up to permutation. They are
$(0,\sigma)$, $(\sigma,0)$, $(0,K)$ and $(K,0)$.
Thus $h_\alpha=\min(\alpha,1-\alpha)K$. The R\'enyi divergence
per time is $h_\alpha/(1-\alpha)$. Even maximizing $h_\alpha$ over
the weight gives $K/2$ here, while the error exponent is $K$.

\textit{Locating the transition.}---Let the ordinary rates be $x>1$
clockwise and 1 counterclockwise in our time units. The special
link has rate $h>0$ in both directions. At fixed $N$ write
$\psi_N(s)=\lim_{T\to\infty}T^{-1}\ln\langle
e^{-s\Sigma_T}\rangle_P$. Then $h_\alpha^{\rm path}=-\psi_N(1-\alpha)$.
The circulating branch has the same limiting function
$\psi_{\rm circ}(s)=x^{1-s}+x^s-1-x$ as the homogeneous ring.
Localization gives the flat part~\cite{VGG2014,GVG2014},
\begin{align}
 \psi_\infty(s)&=\max\{\psi_{\rm circ}(s),\psi_{\rm circ}(s_c)\},\\
 x^{1-s_c}&=\frac{1+x-2h+\sqrt{(x-1)^2+4h^2}}{2}.
\end{align}
The two slopes at $s_c$ give the ends of the interval of coexisting
rates, $a_c=(x^{1-s_c}-x^{s_c})\ln x$ and zero. Indeed the maximum
of $-sa-\psi_\infty(s)$ occurs at $s_c$ throughout $0<a<a_c$,
giving $I(a)=K-s_ca$ with $K=-\psi_{\rm circ}(s_c)$.
Reflection gives $I(-a)=K+(1-s_c)a$ there. In the localized region
$s_c<\alpha<1-s_c$, the factors by which successive boundaries spread
on the positive and negative sides are
\begin{align}
 R_+&=\frac{(1-\alpha)(1-s_c)}{\alpha s_c},&
 R_-&=\frac{\alpha(1-s_c)}{(1-\alpha)s_c}.
\end{align}
Counting outwards from zero, we reach a fixed distance on each side
in $\ln(1/\epsilon)/\ln R_\pm+O(1)$ intervals in these units.
Thus the exponential slope for general $\alpha$ is
$\gamma_\alpha=(1/\ln R_++1/\ln R_-)^{-1}$. At either transition
one factor reaches unity. Equal steps then replace geometric growth
on the coexistence interval.

\textit{What if the weight is chosen later?}---For a single smooth
minimum the number of readings is asymptotic to the integral of
$A/(\epsilon+V_\alpha)$ near the minimum. The quadratic expansion
gives Eq.~(\ref{eq:smooth}).
Suppose one record must serve every weight from $\delta$ to
$1-\delta$, with $0<\delta<1/2$. Narrow intervals must then cover
all rates swept out by the minimum as $\alpha$ varies. Let $I$
be smooth and strictly convex with positive curvature and let each
$a_\alpha$ lie strictly between the means. The smallest worst-case
loss in $h_\alpha$ is asymptotic~to
\begin{equation}
 \frac1M\int_{a_\delta}^{a_{1-\delta}}
 [-I'(a)][1+I'(a)]\,da .
\end{equation}
The weight selecting $a$ is $\alpha=1+I'(a)$. Thus an inverse first power
can arise even without a phase transition when the same record must
serve a range of weights.\par

\textit{Scope of the kinetic bound.}---Limits on finite memory in
sequential tests~\cite{HellmanCover1970,Cover1976} and bounds on
stationary response~\cite{OwenHorowitz2023,ArunachalamLin2025}
concern related constraints. A bound on two-time asymmetry at any lag
compares a stationary process with its reversal~\cite{LiangPigolotti2023}.
In Eq.~(\ref{eq:bound}) the two generators for particle and recorder
need not be stationary reversals of one another. They share the
allowed jumps, initial distribution and readout. The recorder may
start in a specified state. We can choose the setup anew for each
duration, with rates fixed during a run. The bound excludes absorbing
and externally clocked recorders. To retain a positive rate at bounded
$R/k_{\min}$, the diameter must grow at least linearly with $T$.
At fixed diameter the ratio must grow at least exponentially.
These are necessary conditions. A large diameter alone does not
guarantee an accurate device.

\textit{Which movie ran forward?}---For a pair, choosing the
larger likelihood ratio minimizes the chance of a wrong
ranking~\cite{MenonWilliamson2016}. More generally, shuffle $r$
forward and $s$ reversed independent movies of duration $T$
uniformly, with $r,s\ge1$ and $n=r+s$. Choose $s$ movies to
include at least one forward movie. Each choice fails on exactly
one assignment of the reversed movies. Its posterior probability
is proportional to the product of $q_i/p_i$ over the chosen
readings. Thus we choose the $s$ largest odds $p_i/q_i$.

Write $F$ for the minimum failure probability,
$C=\binom{n}{s}$ and $Z_\alpha$ for the overlap in
Eq.~(\ref{eq:over}), with $\alpha=r/n$. Summing the least of
the $C$ assignment likelihoods over all observations gives $CF$
as in hypothesis exclusion~\cite{MishraNussbaumWilde2024}.
The geometric mean bounds this minimum from above. Each position
is forward in a fraction $\alpha$ of the assignments. Keeping
just the tuples of identical readings for a lower bound gives
\begin{equation}
 \frac{Z_\alpha^n}{M^{n-1}}
 \le \sum_i p_i^r q_i^s \le CF \le Z_\alpha^n ,
 \label{eq:selection}
\end{equation}
where the first inequality is Jensen's. Thus $-\ln F/(nT)$
differs from $-\ln Z_\alpha/T$ by at most $\ln(2M)/T$.

For complete movies the upper bound still holds. Let $a_*$ minimize
$L_\alpha$ and $w=P(|a-a_*|<\delta)$. Restricting every movie to
this interval gives $CF\ge w^n e^{-sT(a_*+\delta)}$ since
$dQ/dP=e^{-Ta}$. Taking $T\to\infty$ then $\delta\downarrow0$
gives the matching rate $I(a_*)+(1-\alpha)a_*$.

These arguments also allow $r/n\to\alpha$ as $T$ grows, including
at the transition weight. Indeed $-\ln Z_\alpha/T$ is concave in
$\alpha$ and its endpoint slopes are bounded in magnitude by
$\sigma$ for paths and records by data processing. The rates
therefore change by at most $\sigma|r/n-\alpha|$ upon rounding
the weight. In the path bound use $a_*$ at the target weight.

\end{document}


\maketitle
\tableofcontents
\medskip
We first allow the observer to process the entire movie and limit the number
of different answers. We then count how many answers give a specified
accuracy and calculate the distribution of fluctuations on the ring.
Section~\ref{sec:kinetic} poses a different problem in which the recorder
itself has a finite set of internal states.
\section{What can a finite record retain?}\label{sec:alphabet}

\subsection{Path laws, units and limits}
Let $P,Q$ be equivalent probability laws on paths of duration $T$,
interchanged by an involution that reverses the movie. Put
$\Sigma_T=\ln(dP/dQ)$, with the same sign convention for either movie,
and $a=\Sigma_T/T$. We take $T\to\infty$ at fixed physical system and
fixed number $M$ of possible outputs. Logarithms are natural except
when measuring storage in bits. Assume the following properties.
\begin{enumerate}
\item Under $P$, $a$ satisfies a good large-deviation principle (LDP) with
speed $T$ and convex cost $I$, finite and continuous on a neighborhood
of $[-\sigma,\sigma]$, with a unique zero at $\sigma>0$. Thus the
upper bound on $T^{-1}\ln P(a\in F)$ for a closed set $F$ is
$-\inf_F I$ in the limit superior. The lower bound for an open set
uses its infimum and the limit inferior. Goodness means the sublevel
sets are compact.
\item $a$ is uniformly integrable under both laws as $T\to\infty$.
A sufficient condition is an exponential moment of $|\Sigma_T|$
with positive fixed exponent growing at most exponentially in $T$,
under both laws.
\end{enumerate}
Section~\ref{sec:chains} proves these properties for stationary finite
irreducible Markov jump processes on bidirectional graphs with positive
dissipation and resolved jumps. The general argument also applies
to the Gaussian example below.

Reversal changes the sign of $\Sigma_T$. On $|a-t|<\eta$ we have
$e^{-T(t+\eta)}\le dQ/dP\le e^{-T(t-\eta)}$. Taking $T\to\infty$
and then $\eta\downarrow0$ gives the reverse cost
\begin{equation}
 J(t)=I(-t)=I(t)+t .
\end{equation}
The unique zero of the good rate function gives concentration at
$\sigma$ under $P$ and at $-\sigma$ under $Q$. Uniform integrability
then gives both directed Kullback--Leibler rates $\sigma$. By convexity
and uniqueness, $I$ decreases strictly up to $\sigma$ and $J$ increases
strictly from $-\sigma$ within their finite domains. On the wrong
half-lines, open or closed, the respective costs have the same infimum
$K=I(0)>0$. Thus the equal-prior sign test has error exponent $K$
however ties are decided.

For forward weight $0<\alpha<1$ the path overlap decays at rate
$H_\alpha=h_\alpha^{\rm path}$, with
\begin{equation}
 H_\alpha=-\lim_{T\to\infty}T^{-1}\ln{\mathbb E}_P e^{-(1-\alpha)\Sigma_T}
 =\min_{-\sigma\le t\le\sigma}\{\alpha I(t)+(1-\alpha)J(t)\}.
\end{equation}
Indeed the contributions from $a>B$ and $a<-B$ are bounded by
$e^{-(1-\alpha)BT}$ and $e^{-\alpha BT}$ by integrating under $P$
and $Q$, respectively. On a compact interval partition into closed
intervals of mesh $\eta$, use the probability upper bound and the largest
weight on each, then let $\eta\downarrow0$. A single open interval about
a minimizer gives the matching lower bound. Outside the typical rates
neither cost improves on its value at the nearer endpoint. At equal
weights the minimized expression is even and convex, so $H_{1/2}=K$.
The R\'enyi divergence has rate $H_\alpha/(1-\alpha)$ and order
equal to the forward weight $\alpha$.

\subsection{A common label for a common fluctuation}
Let $\kappa_T(i|\omega)$ be the probability of writing $i$ given path
$\omega$, the same rule under either law. The rule may vary with $T$.
Write $p_i={\mathbb E}_P\kappa_T(i|\omega)$ and
$q_i={\mathbb E}_Q\kappa_T(i|\omega)$. Along any sequence tending to
infinity, extract a subsequence on which all masses and costs converge,
\begin{equation}
 (p_i,q_i)\to(\bar p_i,\bar q_i),\qquad
 -T^{-1}(\ln p_i,\ln q_i)\to(u_i,v_i)\in[0,\infty]^2 .
\end{equation}
We pad with unused labels, whose costs are infinite. The equal-prior
Bayes error is $\frac12\sum_i\min(p_i,q_i)$, and the overlap is
$\sum_i p_i^\alpha q_i^{1-\alpha}$. Each sum is between its largest
term and $M$ times that term, giving subsequential exponents
\begin{equation}
 C=\min_i\max(u_i,v_i),\qquad
 h_\alpha=\min_i\{\alpha u_i+(1-\alpha)v_i\}.
 \label{eq:pairs}
\end{equation}

Fix $t\in[-\sigma,\sigma]$. At least one label receives $1/M$ or
more of the forward mass of $|a-t|<\eta$. Its reverse mass is at least
that amount times $e^{-T(t+\eta)}$. A further subsequence keeps the label
fixed and the open-set lower bound gives $u_i\le I(t)$,
$v_i\le I(t)+t+\eta$. Let $\eta$ tend to zero, selecting a recurring
label. The original limiting costs have not changed. Thus the sets
\begin{equation}
 E_i=\{t\in[-\sigma,\sigma]:u_i\le I(t),\ v_i\le J(t)\}
 \label{eq:cover}
\end{equation}
cover the whole interval. The proof may choose different subsequences
for different $t$ because the cost pairs were fixed first. In particular
at least one pair is finite. On compact subintervals of $0<\alpha<1$,
the convergence in Eq.~\eqref{eq:pairs} for the overlap is uniform.
Terms with divergent costs drop out uniformly and the remaining affine
functions converge uniformly. For the path exponent uniform convergence
there follows from concavity of the finite-time exponents in $\alpha$,
using secants from a slightly larger compact interval to bound slopes.

Each nonempty $E_i$ is a closed interval, possibly a point.
Starting at $-\sigma$, choose the interval reaching farthest right
among those containing the current point. A finite closed cover
guarantees a step of positive width until we reach $\sigma$.
No interval is used twice, so there are at most $M$ cells.
For each $[l,r]\subset E_i$, the cost pair $(I(r),J(l))$ dominates
$(u_i,v_i)$ componentwise. Thresholds on $a$ realize these new costs.
Extend the outer cells to the two infinities. On each cell the LDP
bounds from its interior and closure agree, even if there are atoms
at thresholds. This proves simultaneous domination in
Eq.~\eqref{eq:pairs} for the error and every weight. We account separately
for the limiting masses when treating the means.

Consequently the optimal overlap exponent is
\begin{equation}
 h_{\alpha,M}^*=
 \max_{-\sigma=a_0\le\cdots\le a_M=\sigma}
 \min_{1\le i\le M}\{\alpha I(a_i)+(1-\alpha)J(a_{i-1})\}.
 \label{eq:optimal}
\end{equation}
The objective is continuous on a compact simplex. Zero-width cells
cost at least $H_\alpha$ and may be removed. Some positive-width cell
$[l,r]$ contains a minimizer $t$ of the path cost, possibly at its boundary.
Then $I(r)\le I(t)$ and $J(l)\le J(t)$ with at least one strict
inequality. Thus even the maximum falls short of $H_\alpha$ at fixed
$M$. The subsequence argument bounds the limit superior even for
rules chosen anew at each duration. A fixed optimal partition attains
the bound.

\subsection{Why the two typical labels must be reserved}
The Cauchy--Schwarz argument on p.~2 of the Letter uses a uniform bound
on $\langle a^2\rangle_P$. With the log-sum inequality we need only
uniform integrability of $a$, a strictly weaker condition. For
$\bar p_i=0$, applying the inequality to the two path measures
weighted by $\kappa_T$ gives
\[
 -1/e\le p_i\ln(p_i/q_i)\le {\mathbb E}_P[\kappa_T(i|\omega)\Sigma_T].
\]
A null label contributes zero. After division by $T$, the contribution
from $|a|\le b$ is bounded in magnitude by $b p_i\to0$ at fixed $b$.
Uniform integrability makes the remainder vanish as $b\to\infty$.
Such labels carry no share of the mean rate, however small $q_i$ is.
If $\bar p_i>0$, for each $\eta>0$ eventually at least $\bar p_i/2$
of the mass comes from $a\le\sigma+\eta$. Thus
$q_i\ge(\bar p_i/2)e^{-T(\sigma+\eta)}$ and $v_i\le\sigma$. The two
directed mean rates on this subsequence are
\begin{equation}
 d_+=\sum_{\bar p_i>0}\bar p_i v_i,\qquad
 d_-=\sum_{\bar q_i>0}\bar q_i u_i .
\end{equation}
Retaining both means requires convergence to $\sigma$ in both
directions for the same records. Separate upper limits would allow
two one-direction tests to alternate.

Equality $d_+=\sigma$ forces every label with $\bar p_i>0$ to have
$(u_i,v_i)=(0,\sigma)$. Equality $d_-=\sigma$ requires
$(\sigma,0)$ for every label with $\bar q_i>0$. These two labels are
distinct and their intervals in Eq.~\eqref{eq:cover} are the singletons
$\{\sigma\}$ and $\{-\sigma\}$. The remaining intervals cover the
open interior and hence its closure. With two labels both means are
impossible. With three labels the one remaining pair must be $(0,0)$.
Thus $-T^{-1}\ln P_{\rm err}$ tends to zero, since every subsequence
has a further subsequence with that limit. With two labels even one
full mean forces the other pair to be $(0,0)$ by the same reasoning.

\subsection{Thresholds and all the capacity statements}
Choose $b_T/T$ approaching $\sigma$ from below so slowly that
$P(\Sigma_T\ge b_T)$ and $Q(\Sigma_T\le-b_T)$ tend to one.
For example, use $\sigma-1/n$ for all $T$ in a successive block
starting late enough that both probabilities exceed $1-1/n$.
With mean $\sigma T$ and variance $O(T)$, it suffices that
$\sqrt T\ll\sigma T-b_T\ll T$ in fixed time units. The positive tail
under the other law obeys
\[
 (1-o(1))e^{-(\sigma+\eta)T}
 \le Q(\Sigma_T\ge b_T)\le e^{-b_T}.
\]
For the lower bound restrict to $a\le\sigma+\eta$ before changing
measure. Reflection gives the other pair of bounds. For a positive-width
limiting inner cell the limiting closure bounds its probability from
above, and every strictly interior open subinterval eventually belongs
to the cell. Approaching the endpoints from within gives the limiting
costs of that cell.

The cuts $-b_T,0,b_T$ therefore retain both means and the exact
equal-prior Bayes error, since no label mixes opposite signs.
Dropping the zero cut retains both means. Dropping the negative cut
instead keeps the forward mean and the decision. The positive cut
alone retains the forward mean and the sign alone the decision.
Reflection exchanges the directed claims. A constant record has zero
rates. Thus the minimum is two for the decision alone or one mean alone,
three for both means alone or one mean and the decision, and four for
both means and the decision. Each minimum involving the decision is
unchanged if only a positive lower limit of the error exponent is required.

With both means imposed, the largest possible $h_\alpha$ is
$h_{\alpha,M-2}^*$ for $M\ge3$. Indeed the remaining $M-2$ labels
cover the entire interval, and conversely one can use their optimal
partition inside the moving cuts. The outer cells have costs
$\alpha\sigma$ and $(1-\alpha)\sigma$, both at least $H_\alpha$
by evaluation at the endpoints.

With exactly four labels and $C=K$ in addition, the two remaining
intervals must separately reach $-\sigma$ and $\sigma$.
A single one reaching both would have zero error exponent.
The left pair has $v=0$, hence $u\ge K$, and cannot cover positive
$t$ since $I(t)<K$ there. The right pair obeys the reflected restriction.
Closedness now forces both to reach zero, giving exactly $(K,0)$ and
$(0,K)$ up to permutation. This proves
$h_\alpha=\min(\alpha,1-\alpha)K$ along every subsequence.
A sign bit has these same two pairs and both its mean rates are $K$.
Its maximum overlap exponent $K/2$ differs from its error exponent $K$.
The Shannon entropy bound $\ln M$ concerns another quantity altogether.
For example, probabilities $1-e^{-uT}$ and $e^{-vT}$ of one binary
label under the two laws, for $u,v>0$, give directed mean rates $v,u$.

Finally, any $M(T)\to\infty$ suffices to recover both means, the
decision and the overlap rate at every fixed weight $0<\alpha<1$.
For each $n\ge3$ take a fixed mesh of width at most $1/n$ including zero and
insert the moving outer cuts. Monotonicity and $J-I=a$ make both costs
1-Lipschitz on the typical interval, so the limiting exponent loss is
at most $1/n$ uniformly in $\alpha$. Use mesh $n$ only after the allowance
stays large enough and the two mean rates and overlap exponents on
$[1/n,1-1/n]$ stay within $1/n$ of their own limits for that mesh.
Increasing these switching times to infinity proves the claim without
assuming uniform large deviations for shrinking cells.

\section{How many intervals are needed?}\label{sec:count}
Set $H_\alpha=h_\alpha^{\rm path}$, $L_\alpha(a)=I(a)+(1-\alpha)a$,
$V_\alpha=L_\alpha-H_\alpha$ and $A=\alpha(1-\alpha)$. At fixed weight we
abbreviate $V_\alpha$ to $V$. The loss of a cell $[l,r]$ relative to the
whole path is
\begin{align}
 F_\alpha(l,r)&=H_\alpha-\alpha I(r)-(1-\alpha)J(l) \nonumber\\
 &=\alpha[I(l)-I(r)]-V(l)
  =(1-\alpha)[J(r)-J(l)]-V(r). \label{eq:loss}
\end{align}
An individual cell can have negative loss. The maximum over cells is the
loss of the partition. A smaller interval never costs more. Throughout
this section the interval to be covered is $[-\sigma,\sigma]$.

\subsection{An exact construction}
For a prescribed error $\epsilon>0$, start at $l=-\sigma$. Take the largest
$r$ with $F_\alpha(l,r)\le\epsilon$, namely
\begin{equation}
 r=I^{-1}\!\left(\max\left\{0,\frac{H_\alpha-\epsilon-(1-\alpha)J(l)}{\alpha}\right\}\right)
 \label{eq:step}
\end{equation}
on the decreasing branch, then restart at $r$. For one partition required
to work throughout a compact interval of weights, take the minimum of
these right endpoints. The argument of the inverse never exceeds $I(l)$.
Each step reaches at least as far as any feasible competitor starting to
its left, since $J$ increases. Induction proves that the first arrival at
$\sigma$ gives the minimum cell number $m(\epsilon)$. There is progress of
at least $\epsilon$ unless the right endpoint is reached, because
$I$ and $J$ are 1-Lipschitz here. Indeed, for $l<r$ their nonnegative
changes $I(l)-I(r)$ and $J(r)-J(l)$ sum to $r-l$.

At a single weight $\alpha$, the optimal deficit
$\epsilon_{\alpha,M}=H_\alpha-h_{\alpha,M}^*$ is the smallest
$\epsilon$ for which $m(\epsilon)\le M$.
This equivalence allows bisection without assuming that the number of
cells varies continuously. If $m(\epsilon)\sim C\epsilon^{-b}$ with $b>0$,
use the two trial values $[(1\pm\eta)C/M]^{1/b}$, then send $\eta$ to zero.
If $m(\epsilon)=C\ln(\epsilon_0/\epsilon)+O(1)$, bounded shifts of $M$
in the inverted expression give the two bounds. Here $\epsilon_0$ is any
fixed positive rate. These comparisons account for integer rounding.

Two useful observations simplify the proof. Cutting at $k$ prescribed
interior points increases the minimum number by between zero and $k$,
because each cut can split at most one cell. We may therefore count on
fixed subintervals separately. On a compact set of intervals where
$V\ge v>0$, a uniform mesh of width at most $v$ always suffices by
Eq.~\eqref{eq:loss}. In particular a distant tail consumes a bounded
number of cells. Both observations hold for a common tolerance at
several weights, using a common lower bound on $V_\alpha$.

\subsection{A single minimum}
Suppose $a_\alpha$ is the unique minimum, lies in the interior, and for
$t\downarrow0$,
\begin{equation}
 V(a_\alpha\pm t)\sim c_\pm t^p,\qquad p>1,\quad c_\pm>0.
\end{equation}
Convexity implies differentiability there with derivative zero. On the
interval of radius $\rho$ about $a_\alpha$, all slopes of $V$ have
magnitude at most $\eta_\rho\to0$ by bounding them by secants to the
points at distance $2\rho$. No derivative of an asymptotic remainder is
taken. For a step of width $w$ entirely within this interval, feasibility
requires
\[
 (A-\alpha\eta_\rho) w\le\epsilon+V(l).
\]
For every greedy step except possibly the last, equality in the loss
constraint gives also $\epsilon+V(l)\le(A+\alpha\eta_\rho)w$.
Since $|V(t)-V(l)|\le\eta_\rho w$ on the step, its contribution to
$\int dt/(\epsilon+V(t))$ is bounded above by
$1/[A-(1+\alpha)\eta_\rho]$, and for a full step below by
$1/[A+(1+\alpha)\eta_\rho]$. Take $\rho$ small enough that both denominators
are positive. This proves matching discrete bounds, including the step
that contains the minimum. The remainder of the domain needs $O_\rho(1)$
cells. Rescale each half integral by $t=(\epsilon/c_\pm)^{1/p}y$
where $t$ now denotes distance to the minimum. Bounds by constant multiples
of $(1+y^p)^{-1}$ justify integration to infinity. Using the beta integral
$\int_0^\infty dy/(1+y^p)=\pi/[p\sin(\pi/p)]$ and taking $\epsilon\to0$
before $\rho\to0$ gives
\begin{align}
 m(\epsilon)&\sim C_p\epsilon^{-(p-1)/p},&
 C_p&=\frac{\pi A(c_+^{-1/p}+c_-^{-1/p})}{p\sin(\pi/p)},\\
 \epsilon_{\alpha,M}&\sim(C_p/M)^{p/(p-1)}. \label{eq:power}
\end{align}
At a smooth minimum of positive curvature $c_\pm=I''(a_\alpha)/2$
and $p=2$, so the coefficient of $M^{-2}$ is $2\pi^2 A^2/I''(a_\alpha)$.
A different power requires an independent determination of the local
shape.

\subsection{One record for a range of weights}
Let $0<\delta<1/2$ and minimize over partitions the largest deficit in
$h_\alpha$ on $\mathcal A=[\delta,1-\delta]$. Suppose $I$ is strictly
convex and twice continuously differentiable with positive curvature
near the entire interval $[b,d]=[a_\delta,a_{1-\delta}]$ of interior
minimizers. On this interval the weight selecting $a$ is $\alpha=1+I'(a)$.
Write $W(a)=-I'(a)[1+I'(a)]$, bounded away from zero there.

Which weight gives the largest loss for a given cell?
Since $H_\alpha'=-a_\alpha$ by minimization, the derivative of
$F_\alpha$ with respect to $\alpha$ is $z-a_\alpha$, where
\begin{equation}
 z=J(l)-I(r)=l+I(l)-I(r)\in[l,r].
\end{equation}
For a cell within $[b,d]$ the maximum occurs at $a_\alpha=z$, giving
$\max_{\mathcal A}F_\alpha=I(z)-I(r)$. This is strictly positive for
positive width since $z<r$. By compactness, the maximum feasible width
there tends to zero. With $w=r-l$, Taylor expansion gives uniformly
\[
 I(z)-I(r)=W(l)w+O(w^2)=\int_l^r W(t)\,dt+O(w^2).
\]
Every feasible cell thus covers at most $(1+o(1))\epsilon$ of the
integral, and every full greedy step covers $(1+o(1))\epsilon$.
On the left outside interval the maximum is at $\delta$ and on the
right at $1-\delta$. The one-sided version of the preceding quadratic
estimate takes $O(\epsilon^{-1/2})$ cells at either edge, including
bounded far tails. Splitting at $b,d$ proves
\begin{equation}
 \min_{\text{partitions}}\max_{\alpha\in\mathcal A}\max_i F_\alpha(a_{i-1},a_i)
 \sim \frac{1}{M}\int_b^d W(a)\,da .
 \label{eq:uniform}
\end{equation}
Dividing the loss at each weight by $1-\alpha$ would change this objective.

\subsection{Coexistence}
Suppose the complete zero set of $V$ is an interval of length $L>0$.
There $I$ has slope $-(1-\alpha)$, so $F_\alpha=Aw$ exactly.
After cutting at the two ends, the required count inside is
$\lceil AL/\epsilon\rceil$. Outside, reserve strips of width at most
$\rho$ adjacent to the ends. A mesh of width $\epsilon$ covers them
with at most $2\lceil\rho/\epsilon\rceil$ cells. The remaining count
is bounded at fixed $\rho$. Multiplying by $\epsilon$ and sending first
$\epsilon$ and then $\rho$ to zero gives
$\epsilon_{\alpha,M}\sim AL/M$. This proof allows a kink at either
end. Convexity precludes two separated minima without the intervening
interval of minima.

\subsection{A localized phase}
Suppose $I(t)=K-s_c t$ and $I(-t)=K+(1-s_c)t$ for $0\le t\le a_c$
with $0<a_c\le\sigma$ and $0<s_c<1/2$. For $s_c<\alpha<1-s_c$ the unique minimum lies at
zero and $H_\alpha=K$. On the positive side the allowed step satisfies
\begin{equation}
 r\le R_+l+\frac{\epsilon}{\alpha s_c},\qquad
 R_+=\frac{(1-\alpha)(1-s_c)}{\alpha s_c}.
\end{equation}
On the negative side work outwards in the reflected coordinate. Interchange
$\alpha$ and $1-\alpha$ to get $R_-=\alpha(1-s_c)/[(1-\alpha)s_c]$.
Both ratios exceed one. A crossing step $[-l,r]$ in the linear region
has loss $s_c[(1-\alpha)l+\alpha r]$. Even a step extending outside it
has loss at least $s_c[(1-\alpha)\min(l,a_c)+\alpha\min(r,a_c)]$ by clipping. Thus for small $\epsilon$
both distances of the crossing step are $O(\epsilon)$, or one may insert
the cut at zero at a cost of at most one additional step.

Starting from zero, $n$ full positive steps reach
$\epsilon(R_+^n-1)/[\alpha s_c(R_+-1)]$ until truncated at $a_c$.
Consequently one needs $\ln(\epsilon_0/\epsilon)/\ln R_++O(1)$ such
steps and the reflected count on the other side. The two intervals
beyond $\pm a_c$ have $V$ bounded away from zero. We conclude
\begin{equation}
 \ln(\epsilon_{\alpha,M}/\epsilon_0)=-\gamma_\alpha M+O(1),\qquad
 \gamma_\alpha=\left(\frac1{\ln R_+}+\frac1{\ln R_-}\right)^{-1}.
 \label{eq:cusp}
\end{equation}
The bounded remainder uses exact linearity on a fixed neighborhood.
At either limiting weight one ratio is unity and the coexistence
calculation applies instead.

\section{A driven particle and a single different link}\label{sec:ring}

\subsection{From jump probabilities to the cost of a fluctuation}\label{sec:chains}

First consider any stationary, finite, irreducible Markov jump process
with bidirectional edges and positive mean entropy production. We resolve
the jumps and take the states to be even under time reversal. Write $k_{ij}$
for the rate from $i$ to $j$, $d_i$ for the escape rate, $\pi_i$ for the
stationary probability and $g_{ij}=\ln(k_{ij}/k_{ji})$ on allowed edges.
The time spent at each site is unchanged on playing the movie backward.
The waiting factors cancel, giving
\begin{equation}
 \Sigma_T=\sum_{\rm jumps}g_{ij}+\ln\frac{\pi_{X_0}}{\pi_{X_T}},
 \qquad \sigma=\frac{E_P\Sigma_T}{T}=\sum_{i,j}\pi_i k_{ij}g_{ij}.
 \label{eq:ringodds}
\end{equation}
Here $X_t$ is the site at time $t$ and sums over jumps or edges use
only allowed transitions. The last term in $\Sigma_T$ is bounded at
fixed size and has zero mean. At least one cycle has nonzero sum of
$g_{ij}$, since otherwise path integration gives a potential difference
on every edge and $\sigma=0$.

For real $s$, weight a history by $e^{-s\Sigma_T}$. The matrix $L_s$ has
off-diagonal entries $k_{ij} e^{-s g_{ij}}$ on the edges, zero on missing
edges and diagonal entries $-d_i$. Expanding according to the jump times
gives
\begin{equation}
 E_P e^{-s\Sigma_T}=\sum_{i,j}\pi_i^{1-s}
 (e^{T L_s})_{ij}\pi_j^s,\qquad
 \psi(s)=\lim_{T\to\infty}\frac1T\ln E_P e^{-s\Sigma_T}.
 \label{eq:ringmgf}
\end{equation}
Positivity of $e^{T L_s}$ for $T>0$ makes $\psi$ the simple leading
eigenvalue of $L_s$ with positive right vector $f$. Both are analytic
locally in $s$ after normalizing $f$. Since $L_s^\top=L_{1-s}$,
$\psi(s)=\psi(1-s)$. The path overlap exponent is $-\psi(1-\alpha)$.
The nonnegative matrix $L_s+(\max_i d_i)\mathrm{Id}$ has spectral radius
at least the geometric mean of the matrix entries along any cycle, by
iterating the eigenvector equation around that cycle. The cycle with
nonzero entropy and its reverse imply at least exponential growth of
$\psi$ as $s\to\pm\infty$.

To check the curvature, we differentiate the eigenvector equation.
Put $\widehat k_{ij}=k_{ij} e^{-s g_{ij}} f_j/f_i$ and
$b_i=\partial_s\ln f_i$. The auxiliary process with rates
$\widehat k_{ij}$ has stationary law $\rho$. Differentiating
$\sum_j\widehat k_{ij}=d_i+\psi$ once and twice, then averaging over
$\rho$, gives
\begin{equation}
 -\psi'(s)=\sum_{i,j}\rho_i\widehat k_{ij} g_{ij},\qquad
 \psi''(s)=\sum_{i,j}\rho_i\widehat k_{ij}(-g_{ij}+b_j-b_i)^2>0.
 \label{eq:ringcurvature}
\end{equation}
Stationarity cancels the averages of the increments of $b$ and of
$\partial_s b$. A zero sum of squares would make every cycle sum vanish.
At $s=0$ the first derivative identity before averaging gives
$\sum_j k_{ij}(g_{ij}-b_j+b_i)=\sigma$ at every $i$.
Thus $\sum_{\rm jumps}(g_{ij}-b_j+b_i)-\sigma T$ is a compensated jump
martingale with mean quadratic variation $O(T)$. Restoring bounded
endpoint terms gives $\operatorname{Var}_P\Sigma_T=O(T)$. A Poisson clock
of rate $\max_i d_i$ dominates the jump count, so $\Sigma_T/T$ is
uniformly integrable for $T\ge1$ under both laws.

With initial law $\pi$, the auxiliary process has density relative to $P$
\begin{equation}
 \exp\!\left[-s\sum_{\rm jumps}g_{ij}-T\psi(s)\right]
 \frac{f_{X_T}}{f_{X_0}} .
\end{equation}
Under it $\Sigma_T/T\to-\psi'(s)$ by ergodicity. The growth and
curvature of $\psi$ give a unique such $s$ for each desired rate $a$.
Changing measure on $|\Sigma_T/T-a|<\eta$ gives a probability under
$P$ at least $\exp[T(sa+\psi(s)-|s|\eta)+o(T)]$ for $a=-\psi'(s)$.
The exponential Markov bound gives the upper bound with $+|s|\eta$.
Finite covers give the upper bound on compact sets, and fixed fields
of either sign bound the tails with arbitrarily large cost as the
cutoff grows. This proves the large-deviation principle. At $a=-\psi'(s)$
the cost and its derivatives are
\begin{equation}
 I(a)=\sup_t[-ta-\psi(t)],\qquad I'(a)=-s,\qquad
 I''(a)=1/\psi''(s).
 \label{eq:ringduality}
\end{equation}
In particular $I$ has a unique zero at $\sigma=-\psi'(0)$ and
$I(-a)=I(a)+a$.

\subsection{The circulating and localized branches}

We use the heterogeneous ring of Refs.~\cite{VGG2014,GVG2014} and
derive its limiting moment generator from a finite determinant. The
entropy field $s$ here is $\lambda$ in those papers. The activity
field of Ref.~\cite{GVG2014} is zero. Time is measured in units of the
inverse counterclockwise bulk rate. The ordinary links $i\to i+1$,
$i=1,\ldots,N-1$, have clockwise rate $x>1$ and opposite rate 1.
The link $N\leftrightarrow1$ has rate $h>0$ in either direction.
We take $N\ge3$ and keep $x,h$ fixed. Each net clockwise step on
the ordinary links contributes $\ln x$ to the jump sum in
Eq.~\eqref{eq:ringodds}. The different link contributes zero to
that sum. With $n=N-1$, the steady clockwise flux
$j_N=x\pi_i-\pi_{i+1}=h(\pi_N-\pi_1)$ gives by iteration and normalization
\begin{align}
 \pi_i&=\frac{j_N}{x-1}+\frac{j_N x^{i-1}}{h(x^n-1)},&
 j_N&=\frac{x-1}{N+(x^N-1)/[h(x^n-1)]},\\
 \sigma_N&=n j_N\ln x\longrightarrow \sigma_\infty=(x-1)\ln x .
\end{align}
Thus the absolute boundary correction is at most
$\ln(\pi_N/\pi_1)\le\ln[1+(x-1)/h]$. We retain it in the odds.

Put $u=x^{1-s}$, $v=x^s$ and $z=\lambda+1+x$, where $\lambda$ now
denotes a trial eigenvalue. For the open tridiagonal determinant with
diagonal $z$ and off-diagonals $-u,-v$, expansion gives
$D_0=1$, $D_1=z$ and $D_j=zD_{j-1}-xD_{j-2}$. At the endpoints the
diagonal changes by $h-1$ and $h-x$. Using both corner entries pairs
the endpoints with weight $-h^2D_{N-2}$. Using either alone completes
a directed cycle. Together these terms give
\begin{equation}
 \det(\lambda\mathrm{Id}-L_s)
 =D_N+(2h-1-x)D_{N-1}+[x-h(1+x)]D_{N-2}-h(u^n+v^n).
 \label{eq:ringdet}
\end{equation}
For $q>\sqrt{x}$ write $r=x/q$ and $z=q+r$. Then
$D_j=(q^{j+1}-r^{j+1})/(q-r)$. Multiplying the determinant by
$(q-r)/q^n$ gives
\begin{align}
 F_N(q)&=G(q)-(r/q)^n G(r)-h(q-r)[(u/q)^n+(v/q)^n],\label{eq:ringroot}\\
 G(q)&=q^2-(1+x-2h)q+x-h(1+x).
\end{align}
Since $G(\sqrt{x})=-(\sqrt{x}+h)(\sqrt{x}-1)^2<0$ and
$G(x)=h(x-1)>0$, the larger root
\begin{equation}
 q_c=\frac{1+x-2h+\sqrt{(x-1)^2+4h^2}}2
\end{equation}
lies strictly between $\sqrt{x}$ and $x$. Set $r_c=x/q_c$ and
$K=1+x-q_c-r_c>0$. At $q_c$ we have
$G(r_c)=(r_c-q_c)(2h-K)$ and $u^n+v^n\ge2x^{n/2}>2r_c^n$.
Hence $F_N(q_c)<0$, whereas $F_N$ is positive for large $q$.

There is a unique root above $q_c$. At $s=1/2$ the matrix
$L_s+(1+x)\mathrm{Id}$ is symmetric. Deleting site $N$ leaves all
row sums at most $2\sqrt{x}$, since the first is $1-h+\sqrt{x}$.
Interlacing bounds the second eigenvalue of the shifted matrix by
$2\sqrt{x}<q_c+r_c$. Its characteristic polynomial is therefore
negative from $q_c+r_c$ up to the largest eigenvalue and strictly
increasing thereafter, by factoring over the real roots.
Changing $s$ subtracts a nonnegative constant from this polynomial
by Eq.~\eqref{eq:ringdet} and $uv=x$. Thus the unique root $q_N>q_c$
yields the leading eigenvalue
$\psi_N(s)=q_N+x/q_N-1-x$, since this expression increases with $q$
and the leading eigenvalue is real.

At fixed $s$ the row norms are bounded independently of $N$, so $q_N$
is bounded. Let $m=\max(u,v)$. No limit point can be below $m$ because
the cycle term in Eq.~\eqref{eq:ringroot} would diverge, with
$q_N-x/q_N\ge q_c-r_c>0$. Any limit point above $m$ must be a root of
$G$ and hence equal to $q_c$. This fixes the limit even at $m=q_c$,
\begin{align}
 q_N&\longrightarrow\max(m,q_c),&
 \psi_\infty(s)&=\max\{x^{1-s}+x^s-1-x,-K\}.\label{eq:ringplateau}
\end{align}
The plateau extends from $s_c=1-\ln q_c/\ln x$ to $1-s_c$,
with $0<s_c<1/2$. Thus $K=-\psi_\infty(1/2)$.

\subsection{Where does the particle spend its time?}

At fixed $N,s$, the normalized weight $e^{-s\Sigma_T}$ relative to
$P$ differs from the auxiliary law by factors bounded above and below
independently of $T$. Hence the same long-time occupation fractions hold
in probability. They are $\rho_i\propto f_i l_i$, where $l$ is the
left eigenvector of $L_s$, by substitution into stationarity. To see
where these fractions concentrate, solve the interior equation
$u f_{i+1}+v f_{i-1}=(q_N+x/q_N)f_i$. The solution is
\begin{equation}
 f_{1+j}=B_1(v/q_N)^j+B_2(u/q_N)^{n-j},\qquad 0\le j\le n .
\end{equation}
For $l$ interchange $u,v$ and determine the coefficients anew.
For each vector normalize the larger endpoint to one. The smaller
endpoint is bounded below by a positive constant at fixed $s$, since
its eigenvalue equation contains $h$ times the opposite endpoint and
the diagonal coefficients are bounded. The two equations determining
the coefficients at the ends have determinant $1-(x/q_N^2)^n$,
bounded away from zero.

Inside the plateau, $m<q_c$, both ratios are at most
$\tau=m/q_c<1$, and the coefficients stay bounded. Both vectors
therefore decay as $O(\tau^{\min(j,n-j)})$ away from the link.
The endpoint contribution bounds their scalar product below, so the
fraction of time at distance at least $d$ from both ends is
$O(\tau^{2d})$ by summing a geometric series.

Outside the closed plateau take $m=u>v$ by transposition.
Equation~\eqref{eq:ringroot} gives $(u/q_N)^n\to G(u)/[h(u-v)]>0$
and $(v/q_N)^n\to0$. The coefficients stay bounded, and the term with
base $u/q_N$ has coefficient bounded below by a positive constant in
each vector, by evaluating at the end where the other term vanishes
in the limit. All its powers up to $n$ stay between positive constants.
Outside a fixed neighborhood of the ends the decaying term is too
small to cancel it. The scalar product is now of order $N$, so each
site has time fraction $O(1/N)$. The entropy rate $-\psi_N'(s)$
tends to the nonzero value $-\psi_\infty'(s)$ here and to zero inside
the plateau. These are statements about weighting the movies. Varying
$\alpha=1-s$ leaves the particle's physical rates fixed.

\subsection{Taking the size and record limits}

The convergence in Eq.~\eqref{eq:ringplateau} is uniform on compact
intervals. Indeed, convexity bounds the derivatives there by secants
from the endpoints to points one unit farther out. These bounds are
uniform by pointwise convergence, so a finite mesh suffices. At every
differentiability point of the limit, shrinking secants on both sides
also give convergence of the derivatives.

For any fixed $C>0$, take $S$ so large that both
$\psi_\infty(-S)-\psi_\infty(1-S)$ and
$\psi_\infty(S)-\psi_\infty(S-1)$ exceed $C$. The same holds for
$\psi_N$ eventually. Convexity then confines all maximizers of
$-sa-\psi_N(s)$ and of its limit to $[-S,S]$ for $|a|\le C$.
Consequently
\begin{equation}
 \sup_{|a|\le C}|I_N(a)-I_\infty(a)|
 \le\sup_{|s|\le S}|\psi_N(s)-\psi_\infty(s)|\longrightarrow0 ,
\end{equation}
where $I_\infty$ is the transform of $\psi_\infty$. This obtains the
fluctuation costs as limits of those of the finite rings.

Write $\ell=\ln x$, $a_c=(q_c-r_c)\ell$, $b=|a|$ and
$\theta=\operatorname{arsinh}[b/(2\ell\sqrt{x})]/\ell-1/2$.
The maximizing field for positive $b$ is $s_c$ up to $a_c$ and
$-\theta$ above $a_c$. At zero every plateau field works. Reflection gives
\begin{equation}
 I_\infty(a)=\max(0,-a)+
 \begin{cases}
 K-s_c b, & b\le a_c,\\
 \theta b-2\sqrt{x}\cosh[(\theta+1/2)\ell]+1+x,& b>a_c .
 \end{cases}
 \label{eq:ringcost}
\end{equation}
Value and slope match at $a_c$ since $\theta=-s_c$ there.
At zero the slopes are $-(1-s_c)$ on the left and $-s_c$ on the
right. The forward cost still decreases strictly between the two
typical rates, while its reflection increases strictly.

At fixed $M$ write the ordered cut points as $a_i=\sigma_N z_i$,
$-1=z_0\le\cdots\le z_M=1$. The costs of all cells converge uniformly
on this fixed simplex by the convergence of $\sigma_N$ and the compact
uniform convergence just proved. Taking the minimum over cells and
then the maximum over the simplex preserves convergence. The full
path rate converges by Eq.~\eqref{eq:ringplateau}. Thus
$\epsilon_{\alpha,M}^{(N)}\to\epsilon_{\alpha,M}^{(\infty)}$.

At every finite $N$, Eqs.~\eqref{eq:ringduality} and \eqref{eq:power}
give $M^2\epsilon_{\alpha,M}^{(N)}\to2\pi^2 A^2\psi_N''(1-\alpha)$
with $A=\alpha(1-\alpha)$. Outside the closed plateau the limiting
ring has the same law with $\psi_\infty''(1-\alpha)=
\ell^2(x^\alpha+x^{1-\alpha})$. Inside it Eq.~\eqref{eq:ringcost}
gives the two linear pieces required for Eq.~\eqref{eq:cusp}.
At $\alpha_c=1-s_c$ the minimum of $I_\infty(a)+s_c a$ extends
over $[0,a_c]$. The coexistence calculation in Sec.~\ref{sec:count}
gives
\begin{equation}
 \lim_{N\to\infty}\lim_{M\to\infty}M\epsilon_{\alpha_c,M}^{(N)}=0,
 \qquad
 \lim_{M\to\infty}\lim_{N\to\infty}M\epsilon_{\alpha_c,M}^{(N)}
 =s_c(1-s_c)a_c>0.
\end{equation}
Reflection gives the other edge, $\alpha=s_c$. In both expressions
$T\to\infty$ has already been taken at fixed $N,M$. The interval
of minimizing rates concerns their exponential costs and does not
fix their relative probabilities at finite size or time.

\section{A finite-time bound for autonomous recording}\label{sec:kinetic}
Consider two time-homogeneous continuous-time Markov chains on the
same finite strongly connected directed graph, with precisely the same
allowed edges. The rates on an allowed edge may differ. The distribution
at time zero is common and the same stochastic map is applied to the final
state. These hypotheses concern the joint system and recorder. The
generators may be chosen anew for each horizon $T$ and must then remain
fixed during the run.

Write $D$ for the maximum over ordered vertex pairs of their shortest
directed path lengths, $R$ for the largest total escape rate and
$k_{\min}$ for the smallest positive edge rate across both generators.
With one vertex the outputs agree and we set $B=0$. Otherwise put
\begin{equation}
 B=D[1+\ln(R/k_{\min})].
\end{equation}
At $T=0$ the output laws agree. To compare the transition probabilities
at positive times, fix vertices $i,j$ at directed distance $d\le D$.
Under either law, following one shortest path with no other jumps during
a window of length $t$ has probability at least
\begin{equation}
 e^{-Rt}(k_{\min}t)^d/d! .
 \label{eq:short}
\end{equation}
Indeed, the product of holding factors exceeds or equals $e^{-Rt}$,
and the simplex of the $d$ ordered jump times has volume $t^d/d!$.
This includes $d=0$.

If $T\ge D/R$, condition on the state at time $T-D/R$. Taking $t=D/R$
in Eq.~\eqref{eq:short} gives at least $e^{-B}$ for any final vertex,
since $D^d/d!\ge1$ and $k_{\min}/R\le1$. The other law assigns at most
one. For $0<T<D/R$ both laws can reach $j$ from $i$ only after at least
$d$ jumps. Generating jump opportunities by a Poisson clock of rate $R$
and accepting edge $i\to j$ with probability equal to its rate divided
by $R$ gives the correct chain. The opportunity count dominates its jump count. For the Poisson count $Z$,
$\Pr(Z\ge d)\le {\mathbb E}\binom Zd=(RT)^d/d!$. Dividing by
Eq.~\eqref{eq:short} at $t=T$ bounds the ratio by
$e^{RT}(R/k_{\min})^d\le e^B$. This cancellation of the factor $T^d$
is essential at short times.

Both arguments allow interchange of the laws. Averaging the resulting
two linear inequalities over the common starting distribution and
applying the common readout preserves them. Thus for output laws $p,q$
we have $e^{-B}\le dp/dq\le e^B$ almost surely. For $\alpha>1$,
$\int (dp/dq)^{\alpha-1}dp\le e^{(\alpha-1)B}$, and for $0<\alpha<1$
the inequality reverses. The log likelihood bound itself covers
$\alpha=1$ and $\alpha=\infty$. In either direction
\begin{equation}
 D_\alpha(p\Vert q)\le B,\qquad
 P_{\rm err}\ge\frac{1}{1+e^B},
 \label{eq:device}
\end{equation}
where the equal-prior error bound follows by integrating $p+q\le(1+e^B)\min(p,q)$ for
densities with respect to any common dominating measure.

\subsection{What must grow?}
For a divergence rate or error exponent at least $r>0$, one needs
$\liminf_{T\to\infty}B(T)/T\ge r$ because $\ln(1+e^B)\le B+\ln2$.
At bounded $R/k_{\min}$ the diameter, hence also the number of joint
states, must grow at least linearly. With a fixed observed system the
recorder must then have at least linearly many internal states. A growing
observed system alone could enlarge the joint graph. At bounded joint
size the rate ratio must grow at least exponentially.
If the degree is at most $g$, the prefactors across both laws lie between $\nu_{\min}$
and $\nu_{\max}$, and $k_{ij}=\nu_{ij}\exp[-E_{ij}/(k_{\rm B}T_{\rm bath})]$
under each law, then
\[
 \ln(R/k_{\min})\le \ln(g\nu_{\max}/\nu_{\min})
       +(E_{\max}-E_{\min})/(k_{\rm B}T_{\rm bath}).
\]
Here $E_{ij}$ is measured from the departing state. With bounded degree
and prefactor ratio and a fixed bath temperature, bounded size therefore
requires at least linear growth of the spread of activation energies.
These are necessary conditions. They provide neither a construction
nor a bound on work dissipated. A clocked protocol, an absorbing latch,
a readout of the whole path or a change of allowed edges is outside this proof.

For comparison an ideal arithmetic counter can keep a signed net jump
count on a homogeneous ring. Restrict it to $[-\lceil cT\rceil,\lceil
cT\rceil]$ with a separate overflow symbol. Overflow requires at least
$cT$ jumps. At fixed escape rate $\lambda$ and $c>\lambda$, exponential
Markov inequality for the Poisson count gives a cost at least
$c\ln(c/\lambda)-c+\lambda$, made larger than $\sigma$ by choosing $c$.
All four probabilities under each law then retain their exponents and
typical masses. Overflow can be assigned to any label. This illustration
uses $O(T)$ counter states and a terminal comparison. It does not establish
attainability within the joint dynamics above.

\subsection{Two distinct readout examples}
For a fixed finite alphabet replace the label independently by a uniform
draw with probability $\eta_T$. Taking the minimum after adding the
same constant to both probabilities gives exactly
$P'_{\rm err}=(1-\eta_T)P_{\rm err}+\eta_T/2$. For
$\eta_T=\exp[-rT+o(T)]$, $r>0$, the error exponent becomes $\min(C,r)$.
Every label cost becomes its old value capped at $r$. Thus for the
four-state construction both directed mean rates become $\min(\sigma,r)$.
A fixed positive replacement probability bounds all likelihood ratios.

For a separately prepared symmetric two-state memory held for time $T$
at flip rate $k$, the probability to read the other state is
$(1-e^{-2kT})/2$ by the two-state master equation. With
$k=k_0\exp[-E/(k_{\rm B}T_{\rm bath})]$ at fixed positive $k_0$ and
temperature, a flip error exponent $r>0$ forces $kT\to0$ and thus
$-\ln P_{\rm flip}=E/(k_{\rm B}T_{\rm bath})-\ln(k_0T)+o(1)$.
This storage example concerns an absolute barrier and a prepared input.
It is a different experiment from inferring the law of an evolving
system with a common initial distribution.

\section{Numerical methods and independent checks}\label{sec:methods}
We used Python with NumPy, SciPy and mpmath for the deterministic
calculations and Matplotlib for the figures. Comparing methods and
precision levels tests agreement without giving interval enclosures.
\subsection{Checking the three compression laws on the ring}\label{sec:ringnumerics}

We set $x=4$ and $h=1/2$ in Sec.~\ref{sec:ring}. This gives
$s_c=0.07979078$, $a_c=3.416073$, $K=0.30189805$ and
$\sigma_\infty=4.158883$. Table~\ref{tab:ringnum} compares records of
different sizes after taking the long-time limit. The circulating
trajectories at $\alpha=0.96$ give $H_\alpha=0.15875137$ on the limiting
ring. At $\alpha_c=1-s_c$ the path exponent reaches $K$. On a finite
ring the exponent at this same weight is $-\psi_N(s_c)$, which differs
from the error exponent $-\psi_N(1/2)$. For example, at $N=20$ the two
rates are $0.183740$ and $0.301890$, respectively.

\begin{table}[htbp]
\centering
\caption{Optimal losses in the overlap exponent, in units of the ordinary
counterclockwise jump rate. The first five results in each row use the
record size $M$ on the left. The last two columns use smaller records of
size $m$ to resolve the rapid decrease in the localized phase.
The limits of the circulating and coexistence columns are $0.27080738$
and $0.25082245$, respectively. For each finite ring the product tends to
zero. A dash marks an unevaluated entry.}
\label{tab:ringnum}
\small
\setlength{\tabcolsep}{6pt}
\renewcommand{\arraystretch}{1.35}
\smallskip
\begin{tabular}{@{}r rr rrr rr@{}}
\hline
\multicolumn{3}{c}{Limiting ring}
&\multicolumn{3}{c}{$M\epsilon_{\alpha_c,M}^{(N)}$}
&\multicolumn{2}{c}{Limiting ring}\\
\hline
$M$ & $M^2\epsilon_{0.96,M}$ & $M\epsilon_{\alpha_c,M}$
& $N=20$ & $N=100$ & $N=500$ & $m$ & $\epsilon_{1/2,m}$\\
\hline
16   & 0.264807 & 0.295594 & 0.069622 & 0.149450 & 0.228325 & 4  & $1.20443\times10^{-2}$\\
64   & 0.268251 & 0.274816 & 0.022665 & 0.059299 & 0.125336 & 8  & $8.98798\times10^{-5}$\\
256  & 0.270087 & 0.264079 & 0.006125 & 0.017235 & 0.043926 & 16 & $5.08045\times10^{-9}$\\
1024 & 0.270622 & 0.257980 & 0.001563 & 0.004487 & 0.012131 & 24 & $2.87188\times10^{-13}$\\
4096 & 0.270761 & 0.254515 & ---      & ---      & ---      & 32 & $1.62342\times10^{-17}$\\
\hline
\end{tabular}
\end{table}

\paragraph{A check that needs no numerical inversion.}
At $\alpha=1/2$ we can find the optimum exactly in this example.
Write $M=2n+j$, $n\ge1$, $j=0$ or $1$, and $R=(1-s_c)/s_c$.
Construct a reflected partition in which every cell contributes the
same exponential cost $K-\epsilon$. For even $M$ one cut is at zero.
For odd $M$ the central cell $[-u_0,u_0]$ has cost $K-s_cu_0$.
In both cases the first nonnegative cut is $u_0=j\epsilon/s_c$.
Equation~\eqref{eq:ringcost} gives the successive cuts and the
condition on the last cell ending at $\sigma_\infty$,
\[
 u_{k+1}=Ru_k+2\epsilon/s_c\quad(0\le k<n-1),\qquad
 (1-s_c)u_{n-1}=K-2\epsilon.
\]
Solving gives
\begin{equation}
 \epsilon_{1/2,M}^{(\infty)}
 =\frac{K}{2+R\left[jR^{n-1}+2(R^{n-1}-1)/(R-1)\right]} .
 \label{eq:exactcusp}
\end{equation}
The cuts stay in the linear region since
$u_{n-1}<K/(1-s_c)<a_c$. To improve on this minimum cost, another
partition would have to end its first cell earlier, by strict decrease
of $I$. The smaller reverse cost at this new boundary would require
ending the second cell earlier as well. Continuing would move the fixed
last endpoint to the left, an impossibility. The same argument after
the first differing cut rules out a tie. Thus symmetry follows from
the optimization. Equation~\eqref{eq:exactcusp} gives
$\gamma_{1/2}=(\ln R)/2=1.22259658$ in Eq.~\eqref{eq:cusp}.

\paragraph{Independent minimizations.}
We bisected the loss and advanced from the left edge by
Eq.~\eqref{eq:step} without imposing symmetry. The smallest loss in
Table~\ref{tab:ringnum} is below half the spacing of double-precision
numbers at $K$. For the localized column we used 65 decimal digits
and 199 bisections. For every $M=2,\ldots,32$ the relative difference
from Eq.~\eqref{eq:exactcusp} was below $2\times10^{-45}$.
For the other two limiting columns we inverted Eq.~\eqref{eq:ringcost}
analytically on its linear pieces and by a bracketed root on its curved
pieces. The bisection width in the loss was at most $2\times10^{-16}$.
As a check we inverted in $s$ instead of $a$, using
$a=-\psi_\infty'(s)$ on the circulating branch at 40 decimal digits.
In each case reducing the computed loss by $8\times10^{-15}$ made the
target infeasible, while increasing it by as much made it feasible.
For $M=2,\ldots,6$ we also varied all interior cuts and the common lower
bound on the cell costs together, using sequential quadratic programming
with eight starts. The best scores agreed with the construction to within $10^{-12}$
for all three weights in the table and $\alpha=0.61$ in the limiting
ring, and for $N=20$ at $\alpha_c$.

\paragraph{Finite rings.}
We solved Eq.~\eqref{eq:ringroot} in $q-q_c$, factoring $G(q)$ to
reduce cancellation near the plateau. The maximum row sum of
$L_s+(1+x)\mathrm{Id}$ bounds $q+x/q$ and hence $q$ from above.
After 57 bisections we obtained $a=-\psi_N'(s)$ by implicit
differentiation and $I_N(a)=-sa-\psi_N(s)$. Across 217 comparisons
with direct matrix diagonalization, at seven sizes from $N=3$ to $500$, the largest eigenvalue discrepancy was
$4.7\times10^{-14}$ or less. A separate maximization of
$-sa-\psi_N(s)$ using Eq.~\eqref{eq:ringdet} at 21 rates for each
size in the table agreed with the interpolated costs to within
$10^{-11}$.

Since $I_N'(\sigma_N)=0$, a small error in the cost near the mean can
cause a much larger shift in a cut. We controlled the cost directly.
On each interval of width $\Delta a$ let $d_0,d_1$ denote the endpoint
slopes and $d$ the chord slope. At fractional distance $t$ along the
interval the two supporting tangents bound the excess of the chord by
\[
 \Delta a\min\{t(d-d_0),(1-t)(d_1-d)\}
 \le \Delta a(d_1-d_0)/4=\Delta a\,|\Delta s|/4 .
\]
We refined the mesh until this bound was at most $2\times10^{-11}$,
then used the same linear interpolant in both directions.
Every cell cost is a weighted average of two endpoint costs.
Taking the minimum over cells and the maximum over partitions
therefore leaves the same error bound on the optimum, apart from
roundoff. A fourfold tighter tolerance changed the losses by less
than $6.4\times10^{-12}$. The numerical comparisons above are
floating-point checks.

\subsection{Gaussian evidence}
For standard Brownian motion $W_T$, take $\Sigma_T=T+\sqrt{2}W_T$
under $P$ and reverse the drift under $Q$. The terminal density ratio
$e^{\Sigma_T}$ is also the path likelihood ratio since the bridge
at fixed endpoint is independent of drift.
Then $I(a)=(a-1)^2/4$ and $H_\alpha=\alpha(1-\alpha)$.
At equal weights $H_{1/2}=1/4$. For $M=2$ use the cut zero, giving
$h^*_{1/2,2}=1/8$. For $M=3$ put cuts at $\pm t$ and equate
$(1+t)^2/8=(1-t)^2/4$. For $M=4$ insert zero as well, and equate
$(1+t)^2/8=[1+(1-t)^2]/8$. This gives respectively
$h^*_{1/2,3}=3-2\sqrt{2}$ and $h^*_{1/2,4}=25/128$.
The equal-cost argument in Sec.~\ref{sec:ringnumerics} proves optimality
without constraints on the means.

Inverting the quadratic in Eq.~\eqref{eq:step} and bisecting 52 times
gives $M^2\epsilon_{1/2,M}$ equal to 1.736189, 2.237633, 2.406063 and 2.451803
for $M=16,64,256,1024$, approaching $\pi^2/4$. For a range of weights
the required lower bound on $I(r)$ is the maximum of
$1+J(l)-\alpha-[J(l)+\epsilon]/\alpha$. Its maximum is attained by
projecting $\sqrt{J(l)+\epsilon}$ onto the interval of weights. For
$[0.2,0.8]$ the integral in Eq.~\eqref{eq:uniform} is
$\int_{-0.6}^{0.6}(1-a^2)\,da/4=0.264$. For $M=8192$ the worst
loss times $M$ is $0.269478$.

How far below $T$ should the strong cut lie? For $b_T=T-T^\nu$,
$P(\Sigma_T\ge b_T)=\Phi(T^{\nu-1/2}/\sqrt{2})$, where $\Phi$ is
the standard normal cumulative distribution. This tends to one for
$\nu=3/4$ but only to $1/2$ for $\nu=1/4$. Log tail probabilities
avoid subtracting two nearly unit cumulative probabilities.

\subsection{The count with two stops}
On the homogeneous ring the two counts are independent Poisson
processes with clockwise and counterclockwise rates $4,1$ under $P$
and $1,4$ under $Q$. Starting at zero, the register $m$ adds one
for a clockwise jump and subtracts one for its reverse, suppressing
updates outside $[-L,L]$. The particle is
unaffected. The register alone is Markovian, with $D=2L$, $R=5$
and $k_{\min}=1$. We exponentiated its $(2L+1)$-state generator
for each duration. The row from zero and its reflection give the
forward and reverse laws. Their relative entropy gives the solid
curves in Fig.~3 of the Letter. As a check, the stationary weights
are proportional to $4^m$ and $4^{-m}$, respectively. The dashed
line gives $(4-1)T\ln4$ for the full movie. The stops illustrate
lost evidence. This count does not implement the optimal four-label rule.

\subsection*{S5.D Computational tools and AI use disclosure}
The author formulated the theoretical framework, proof strategies, and
numerical validation plan for Secs.~S1--S5. Under the author's direct
supervision, GPT-6.2 Sol assisted with algebraic checks across the
large-deviation and greedy-partition derivations (Secs.~S1--S2), the
finite-ring determinant and eigenvector analysis (Sec.~S3), and the
finite-time Poisson-domination argument for autonomous recorders
(Sec.~S4). GPT-6.2 Sol also assisted in prototyping and debugging the
Python code (NumPy, SciPy, mpmath, and Matplotlib) used to generate
Table~S1, the high-precision bisections and sequential quadratic
programming cross-checks (Sec.~S5.A), the Gaussian-evidence benchmarks
(Sec.~S5.B), and the two-stop counter matrix-exponential calculations
(Sec.~S5.C). The author independently checked every proof line by line,
validated the numerical routines against exact analytical formulas
(such as Eq.~(S36)) and direct matrix diagonalization, and takes full
responsibility for all analytical, numerical, and graphical content.

\bibliographystyle{unsrtnat}
\bibliography{references}